\documentclass[a4paper]{panle}
\usepackage{url}
\usepackage{cite}
\usepackage{wrapfig}
\usepackage{graphicx}
\usepackage{amssymb}
\usepackage{amsfonts}
\usepackage{amsmath}
\usepackage{longtable}
\usepackage{rotating}
\usepackage{lscape}
\usepackage{epsfig}
\usepackage{multirow}
\usepackage{bm}

\originalTeX
\begin{document}
	
	\title{Alignment and orientation of CH$_3$Br\\ by optical and THz laser pulse}
	\maketitle
	\authors{E.\,A.~Koval\,$^{a,}$\footnote{E-mail: e-cov@yandex.ru}}
	\setcounter{footnote}{0}
	\from{$^{a}$\,Bogoliubov Laboratory of Theoretical Physics, Joint Institute for Nuclear Research, Dubna, Moscow Region 141980, Russian Federation}
	
	\begin{abstract}
		
		This work presents a theoretical study of the alignment and orientation of CH$_3$Br molecules induced by optical and terahertz (THz) laser pulses in the absence of a static electric field. The rotational dynamics of the symmetric top molecule is simulated by solving the time-dependent Schr\"odinger equation. We demonstrate that a non-resonant optical pump pulse and a THz kick allows for achieving high degrees of alignment and orientation. The dependence of the alignment and orientation on the pulse  duration for optical and THz is investigated. The results show that the pulse duration is an efficient tool for controlling molecular rotational states, which is important for applications in molecular optics and chemical reaction dynamics.
	\end{abstract}
	\vspace*{6pt}
	
	\noindent
	PACS: 33.20.Sn; 42.50.Md; 42.65.Re
	\section*{INTRODUCTION}
	\label{sec:intro}
	
	The control of molecular rotational degrees of freedom by shaped laser pulses enables alignment and orientation with broad applications in physics and chemistry \cite{Stapelfeldt2003,Koch2019}. For symmetric top molecules, methyl halides (CH$_3$X) are particularly attractive due to their favorable rotational constants and permanent dipole moments \cite{Babilotte2016,Luo2015}. Nonadiabatic laser-induced orientation of rotational-state-selected CH$_3$Br has been measured by Luo~\cite{Luo2015}. Orientation of CH$_3$I by THz pulses in the absence of a static electric field (referred to as field-free orientation hereafter) has been observed at high temperature, with numerical simulations reproducing the experimental signals \cite{Babilotte2016}.   
	Here we analyze optical and THz pulses effect on CH$_3$Br, with the rotational dynamics simulated by solving the time-dependent Schr\"odinger equation \cite{Lapert2009}. The scheme is of interest for molecular optics and chemical reaction dynamics.
	
	\label{sec:theory}
	\section{Theory}
	
	We analyze the rotational dynamics of a CH$_3$Br molecule, interacting with a linearly polarized laser field $E(t)$. The molecule is assumed to be in its ground vibronic state, so the rigid rotor approximation is applied. 
	The time-dependent Schr\"odinger equation 
	\[
	i\hbar\partial_t|\Psi(t)\rangle  
	\]
	\begin{equation}
		= \left[B J^2 + (A - B) J_z^2 - \mu E(t) \cos\theta - \frac{1}{2} (\alpha_{\parallel} - \alpha_{\perp}) E(t)^2 \cos^2\theta\right]|\Psi(t)\rangle,
	\end{equation}
	is solved numerically, 
	where $A \equiv B_z$ and $B \equiv B_x = B_y$ are rotational constants along the symmetry axis and perpendicular to it, respectively, $J$ is the total angular momentum operator, $J_z$ is its projection onto the molecular symmetry axis, $\alpha_{\parallel} (\alpha_{\perp})$ is the parallel (perpendicular) component of the polarizability tensor, $\mu$ is the permanent dipole moment, and $\theta$ is the angle between the molecular axis and the polarization direction of the laser field.
	
	The electric fields of light pulses linearly polarized along the \(Z\)-axis are assumed hereafter. For a Gaussian pulse shape with a single central frequency, \(\omega\), the \(Z\) component of the electric field is given as
	\begin{equation}
		E_z(t) = E_0(t)\cos(\omega t + \phi)
	\end{equation}
	where \(E_0(t)=E_{\max}\exp\!\left[-{4\ln 2\, t^2}/\tau^2\right]\) is the envelope Gaussian function, \(\tau\) is the FWHM pulse duration and \(\phi\) is the carrier envelope phase.
	The time-dependent degree of alignment (orientation) of a symmetric top molecule is analyzed by the expectation value 
	\[
	\langle\cos^2(\theta)\rangle(t) = \langle\Psi(t)|\cos^2(\theta)|\Psi(t)\rangle\,\qquad
	(\langle\cos(\theta)\rangle(t) = \langle\Psi(t)|\cos(\theta)|\Psi(t)\rangle)\,
	\]
	where \(\theta\) is the angle between the molecular symmetry axis and the lab-fixed \(Z\) axis. The rotational wave packet is expressed as
	\begin{equation}
		|\Psi(t)\rangle = \sum_{J,K,M} C_{J,K,M}(t)|JKM\rangle,
	\end{equation}
	where, \(|JKM\rangle\) are the symmetric top rotational eigenstates. 
	
	The initial population of the \(i^{th}\) rotational state is calculated using Boltzmann distribution \(P_i = {g_i e^{-E_i/kT}}/{\sum_l g_l e^{-E_l/kT}}\),
	where \(k\) is the Boltzmann constant, \(T\) is the rotational temperature, \(E_i\) is the energy of the \(i^{th}\) rotational state, and \(g_i\) is the nuclear spin statistical weight of the \(i^{th}\) rotational state.
	
	\section{Results}
	\label{sec:results}

	\subsection{Alignment of CH$_3$Br by optical pulse\\ \\}

	\begin{figure}[p]
		\centering
		\includegraphics[width=0.5\linewidth]{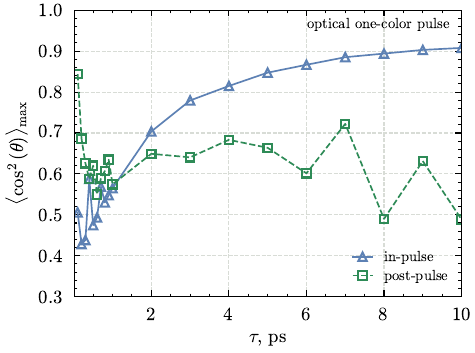}
		
		\caption{The dependence of the maximum degrees of in-pulse and post-pulse alignment on the optical pulse FWHM duration $\tau$ at $T=1$~K.}
		\label{fig:opt_scan}
	\end{figure}
	
	\begin{figure}[p]
		
		\centerline{\begin{minipage}[t]{0.475\linewidth}
				\centering
				\includegraphics[width=1\linewidth]{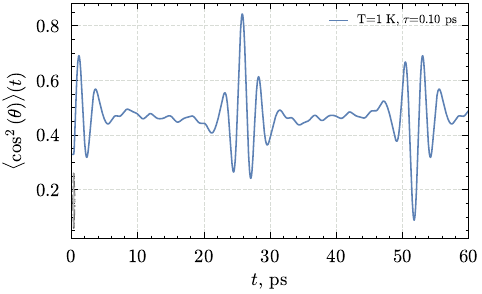}
				\caption{$\langle\cos^2\theta\rangle(t)$ for short optical pulse $\tau=0.1$~ps,
					{$T=1$~K}, {$I=30$~TW/cm$^2$}.}
				\label{fig:opt_short}
			\end{minipage}
			\hfil
			\begin{minipage}[t]{0.475\linewidth}
				\centering
				\includegraphics[width=1\linewidth]{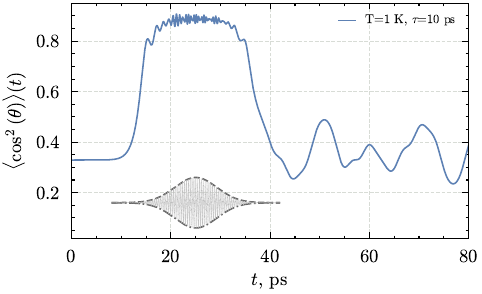}
				\caption{$\langle\cos^2\theta\rangle(t)$ for long optical pulse $\tau=10$~ps,
					{$T=1$~K}, {$I=30$~TW/cm$^2$}.}
				\label{fig:opt_long}
		\end{minipage}}
	\end{figure}
	
	\begin{figure}[p]
		\centering
		\begin{minipage}[t]{0.475\linewidth}
			\centering
			\includegraphics[width=\linewidth]{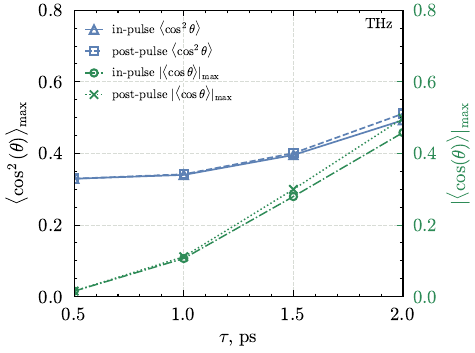}
			\caption{Maximum in-pulse and post-pulse
				$\langle\cos^2\theta\rangle$ and $|\langle\cos\theta\rangle|$
				dependence on the THz pulse FWHM duration $\tau$ at {$T=1$~K}, {$I=5\times10^{-4}$~TW/cm$^2$}.}
			\label{fig:thz_scan}
		\end{minipage}
		\hfill
		\begin{minipage}[t]{0.475\linewidth}
			\centering
			\includegraphics[width=\linewidth]{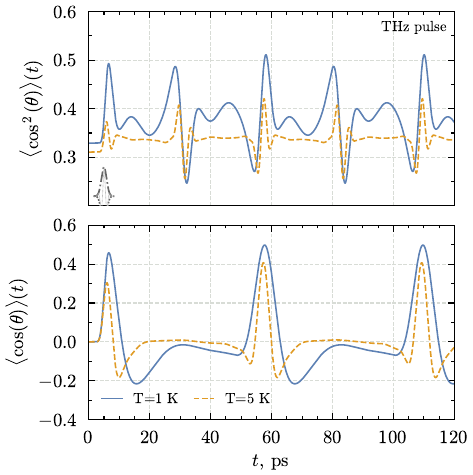}
			\caption{$\langle\cos^2\theta\rangle(t)$ (top) and
				$\langle\cos\theta\rangle(t)$ (bottom) for $\tau=2$~ps at
				$T=1$~K (solid) and $T=5$~K (dashed), $I=5\times10^{-4}$~TW/cm$^2$.}
			\label{fig:thz_time}
		\end{minipage}
	\end{figure}
	
	The optical pulse ($\lambda = 800$~nm) interacts with CH$_3$Br via the polarizability, since the dipole term vanishes after time averaging.
	The degree of alignment reached during the pulse is referred to as the in-pulse alignment, and the degree of alignment reached after the pulse as the post-pulse alignment. Figure~\ref{fig:opt_scan} shows the maximum values of the in-pulse and post-pulse alignment $\langle\cos^2\theta\rangle$ versus the pulse FWHM duration $\tau$ at $T=1$~K. The solid and dashed curves are compared at the same $\tau$, but they refer to different moments: the solid curve gives the maximum alignment reached during the pulse, while the dashed curve gives the maximum alignment reached after the pulse. The maximum value of the in-pulse alignment grows monotonically and saturates at $\sim 0.9$ for long pulses, while the maximum value of the post-pulse alignment is non-monotonic: it peaks at intermediate $\tau$ and decreases in the
	adiabatic limit. This reflects the competition between impulsive excitation, which creates a long-lived rotational wave packet, and adiabatic alignment, which exists only while the field is on.
	
	Figures~\ref{fig:opt_short} and~\ref{fig:opt_long} show $\langle\cos^2\theta\rangle(t)$ for $\tau=0.1$~ps and $10$~ps. For the short pulse the alignment exhibits sharp revivals with peak values up to $\sim 0.8$, while for the long pulse it follows the envelope adiabatically and reaches $\sim 0.9$ during the pulse, followed by a slow decay. Thus, in-pulse maximum $\langle\cos^2\theta\rangle_{max} \approx 0.9$ and post-pulse maximum $\langle\cos^2\theta\rangle_{max} \approx 0.5$ at $\tau = 10$~ps correspond to the values of solid and dashed curves respectively in Fig.~\ref{fig:opt_scan}.
	The pulse duration thus provides an efficient control knob for the alignment dynamics.
	
	\bigskip
	
	\subsection{Alignment and orientation of CH$_3$Br by THz pulse\\ \\}
	
	The THz pulse interacts via the permanent dipole and produces both alignment and orientation. The polarizability term does not affect dynamics due to THz pulse intensities several orders of magnitude lower than those of optical pulses. Figure~\ref{fig:thz_scan} shows the maximum in-pulse and post-pulse values of $\langle\cos^2\theta\rangle$ and $|\langle\cos\theta\rangle|$ versus the FWHM duration $\tau$ at $T=1$~K. Both quantities grow with $\tau$; the post-pulse orientation reaches $\sim 0.5$ at $\tau=2$~ps, indicating efficient field-free orientation. In-pulse values exceed post-pulse ones, since orientation is partially lost after the pulse.

	Figure~\ref{fig:thz_time} shows the time-dependent dynamics at $\tau=2$~ps for $T=1$~K and $5$~K. At $T=1$~K the orientation reaches $\sim 0.5$ and the alignment $\sim 0.55$; at $T=5$~K thermal averaging reduces them to $\sim 0.4$ and $\sim 0.43$, respectively. Field-free revivals persist after the pulse, most pronounced at low temperature. Thus the THz pulse efficiently controls both alignment and orientation, with temperature playing a crucial role.
	\section*{CONCLUSIONS}
	In this work, we have theoretically investigated the alignment and orientation of CH$_3$Br molecules induced by a non-resonant optical pulse and a THz pulse. A short optical pulse ($\tau=0.10$~ps) produces alignment with $\langle\cos^2\theta\rangle$ reaching $\sim 0.8$ at revival maxima, while a long optical pulse ($\tau=10$~ps) yields adiabatic alignment with $\langle\cos^2\theta\rangle \sim 0.9$ during the pulse. A THz pulse produces both alignment and orientation, with $|\langle\cos\theta\rangle|$ reaching $\sim 0.5$ for $\tau=2$~ps at $T=1$~K. The orientation is temperature-dependent and decreases to $\sim 0.3$ at $T=5$~K due to thermal averaging, while the alignment is less affected. The degree of alignment and orientation can be optimized by adjusting the pulse parameters, including the intensity, duration, and temperature.
	\section*{CONFLICT OF INTEREST}
	The authors declares that he has no conflicts of interest.
	\bibliographystyle{pepan}
	\bibliography{K10_biblio}

@article{Stapelfeldt2003,
      author         = "Stapelfeldt, H. and Seideman, T.",
      title          = "{Colloquium: Aligning molecules with strong laser pulses}",
      journal        = "Rev. Mod. Phys.",
      volume         = "75",
      year           = "2003",
      number         = "2",
      pages          = "543--557",
      note = {\url{https://doi.org/10.1103/RevModPhys.75.543}},
}

@article{Koch2019,
      author         = "Koch, C. P. and Lemeshko, M. and Sugny, D.",
      title          = "{Quantum control of molecular rotation}",
      journal        = "Rev. Mod. Phys.",
      volume         = "91",
      year           = "2019",
      number         = "3",
      pages          = "035005",
      note = {\url{https://doi.org/10.1103/RevModPhys.91.035005}},
}

@article{Babilotte2016,
      author         = "Babilotte, P. and Hamraoui, K. and Billard, F. and Hertz, E. and Lavorel, B. and Faucher, O. and Sugny, D.",
      title          = "{Observation of the field-free orientation of a symmetric-top molecule by terahertz laser pulses at high temperature}",
      journal        = "Phys. Rev. A",
      volume         = "94",
      year           = "2016",
      number         = "4",
      pages          = "043403",
      note = {\url{https://doi.org/10.1103/PhysRevA.94.043403}},
}

@article{Luo2015,
      author         = "Luo, S. Z. and Zhu, R. H. and He, L. H. and Hu, W. H. and Li, X. K. and Ma, P. and Wang, C. C. and Liu, F. C. and Roeterdink, W. G. and Stolte, S. and Ding, D. J.",
      title          = "{Nonadiabatic laser-induced orientation and alignment of rotational-state-selected CH$_3$Br molecules}",
      journal        = "Phys. Rev. A",
      volume         = "91",
      year           = "2015",
      number         = "5",
      pages          = "053408",
      note = {\url{https://doi.org/10.1103/PhysRevA.91.053408}},
}

@article{Lapert2009,
      author         = "Lapert, M. and Gu\'erin, S. and Sugny, D.",
      title          = "{Optimal control of molecular alignment and orientation}",
      journal        = "Phys. Rev. A",
      volume         = "80",
      year           = "2009",
      number         = "2",
      pages          = "023416",
      note = {\url{https://doi.org/10.1103/PhysRevA.80.023416}},
}
	\end{document}